\documentclass[conference]{IEEEtran}
\IEEEoverridecommandlockouts
\usepackage{cite}
\usepackage{amsmath,amssymb,amsfonts}
\usepackage{graphicx}
\usepackage{textcomp}
\usepackage{xcolor}
\usepackage[a4paper, total={184mm,239mm}]{geometry}
\usepackage{booktabs}
\usepackage{multirow}

\usepackage{enumitem}
\usepackage{algorithm}
\usepackage[noend]{algpseudocode} 
\usepackage{tikz}

\def\BibTeX{{\rm B\kern-.05em{\sc i\kern-.025em b}\kern-.08em
    T\kern-.1667em\lower.7ex\hbox{E}\kern-.125emX}}

\begin{document}


\title{Verti-Channel HBM for Thermal and Datapath Locality in 3D Memory-on-Processor Stack\\}

\author{\IEEEauthorblockN{Tharunya Yogananda, Zirui Wang, Weilun Wang, and Wantong Li}
\IEEEauthorblockA{
University of California, Riverside, CA, USA \\
Email: wantong.li@ucr.edu}
}


\maketitle

\begin{abstract}
High bandwidth memory (HBM) stacked above the compute die shortens signaling distance, but it creates a severe thermal challenge for memory-on-processor stacks. 
Conventional channel layouts also retain long lateral paths from through-silicon vias (TSVs) to DRAM banks and to the compute units (CUs) that consume the data, limiting datapath locality.
We propose Verti-Channel (VC) HBM, which realizes each HBM4 channel as a vertical column with a local TSV array above its CU. The resulting CU-VC tile shortens the bank-to-TSV route, returns data in zero fabric hops, and places compute tasks with their data under thermal-aware placement. Compared against a planar HBM baseline with centralized TSVs, VC-HBM under natural mapping lowers peak DRAM temperature by 27.5$^\circ$C on FLAME-MoE and 22.6$^\circ$C on Llama-3.1, while supporting 1.28$\times$ the normalized load before reaching a 105$^\circ$C cap.
Per-VC adaptive refresh cuts refresh operations by up to 49.4\% and memory energy by 9.8\% compared with global adaptive refresh.
VC-local KV cache execution reaches 5.4$\times$ the KV scan service rate of the same owner execution on distributed-TSV planar.
\end{abstract}


\section{Introduction}

High bandwidth memory (HBM) integrated directly above a compute die has become a critical direction to tightly couple memory and artificial intelligence (AI) accelerators~\cite{sharda2025stacked,cao2026pnm}. The emerging 3D memory-on-processor architecture provides shorter signaling distances, higher interconnect density, and a smaller package footprint than 2.5D interposer-based HBM~\cite{yoon2026nmchbm,li2023h3datten}. 
Modern AI accelerators already lay out the compute die as a regular array of processing elements (PEs)~\cite{adaikkalavan20262}, grouped into compute units (CUs) that create the opportunity to place a dedicated memory channel directly above each CU.

Stacking HBM with conventional planar channel layout creates two critical challenges. On the thermal front, 3D HBM-on-GPU integration reaches peak die temperatures exceeding 140$^\circ$C under representative AI workloads, requiring aggressive system-technology co-optimization to stay thermally feasible~\cite{iedm2025,chen2026glass}.
Two heat sources compound, as high CU power density drives heat vertically through the stack, while concurrent HBM activity adds heat from long lateral data movement from DRAM banks to centralized through-silicon vias (TSVs)~\cite{yang2026vdie}.
Logical channel partitioning leaves both CU placement and the physical memory-access geometry unchanged.
On the datapath front, direct 3D stacking removes the 2.5D interposer crossing but does not make each CU local to an entire channel. 
A conventional channel still spans a lateral bank region and terminates at a centralized TSV column, so even a privately owned channel keeps both its bank-to-TSV path on the memory die and its TSV-to-CU return path on the compute die laterally distributed. 

We propose Verti-Channel (VC) HBM to tackle these challenges suffered by conventional HBM and make 3D memory-on-processor feasible. VC-HBM arranges each channel vertically through the entire die stack, with local TSVs placed adjacent to the corresponding bank groups. This produces a vertical CU-VC tile in which a CU's primary memory channel sits physically above it. The alignment shortens the bank-to-TSV route and removes the compute die return path together, and it lets thermal placement spread heat without giving up locality.
The compact channel footprint also enables a new bank domain architecture with dedicated column paths.
We quantify VC-HBM's effects on peak DRAM temperature, maximum supported load under a thermal cap, per-VC adaptive refresh, and compute die's fabric energy and latency using representative AI workloads. We also demonstrate an application advantage of VC-HBM towards VC-local KV cache execution for long-context decoding.

\section{Background and Related Work}
\label{sec:background}

In conventional HBM implementations each channel's TSVs sit in centralized columns, and the lateral bank-to-TSV route accounts for nearly half of DRAM data movement energy~\cite{foldedbanks}. Because this movement is spread along the bank region, it also acts as a distributed heat source within the DRAM die. DRAM retention compounds the pressure because higher temperatures require progressively more frequent refresh, reducing available bandwidth~\cite{dataconvection}.
Existing HBM architectures leave a channel's physical footprint independent of the compute that consumes it, so shortening one access path leaves the other intact. Folded Banks distributes TSVs across the DRAM die and folds banks, cutting on-die movement by up to 16$\times$, but positions them by the bank floorplan, so returned data still lands wherever the DRAM layout dictates and not beneath the consuming CU~\cite{foldedbanks}. Fine-grained DRAM narrows channel granularity without relocating TSVs toward compute~\cite{fgdram}. Commercially deployed GPU partitioning assigns channel ownership to compute partitions, yet the owned channel's banks and TSVs keep their original placement~\cite{adaikkalavan20262}. RoMe redesigns the host HBM interface around row-granularity accesses to add channels, a change visible to the controller~\cite{nam2026rome}. Runtime thermal management migrates data and adapts refresh, treating heat after it forms without changing where movement occurs~\cite{sikal2024ml}. 
Hybrid Memory Cube uses vertical partitioning for bandwidth~\cite{ahn2015scalable}, whereas VC-HBM aligns HBM4 channels with CUs to preserve locality during thermal-aware placement.\
HBM4 controller partitioning has been studied between the host and base die~\cite{yogananda2026hbm}, and VC-HBM optimizes physical channel placement and CU-to-memory locality.

\section{Vertical Channel HBM Architecture}
\label{sec:architecture}

\subsection{Overview of VC-HBM Architecture and Bank Domains}

\begin{figure}[t]
\centering
\includegraphics[width=\columnwidth]{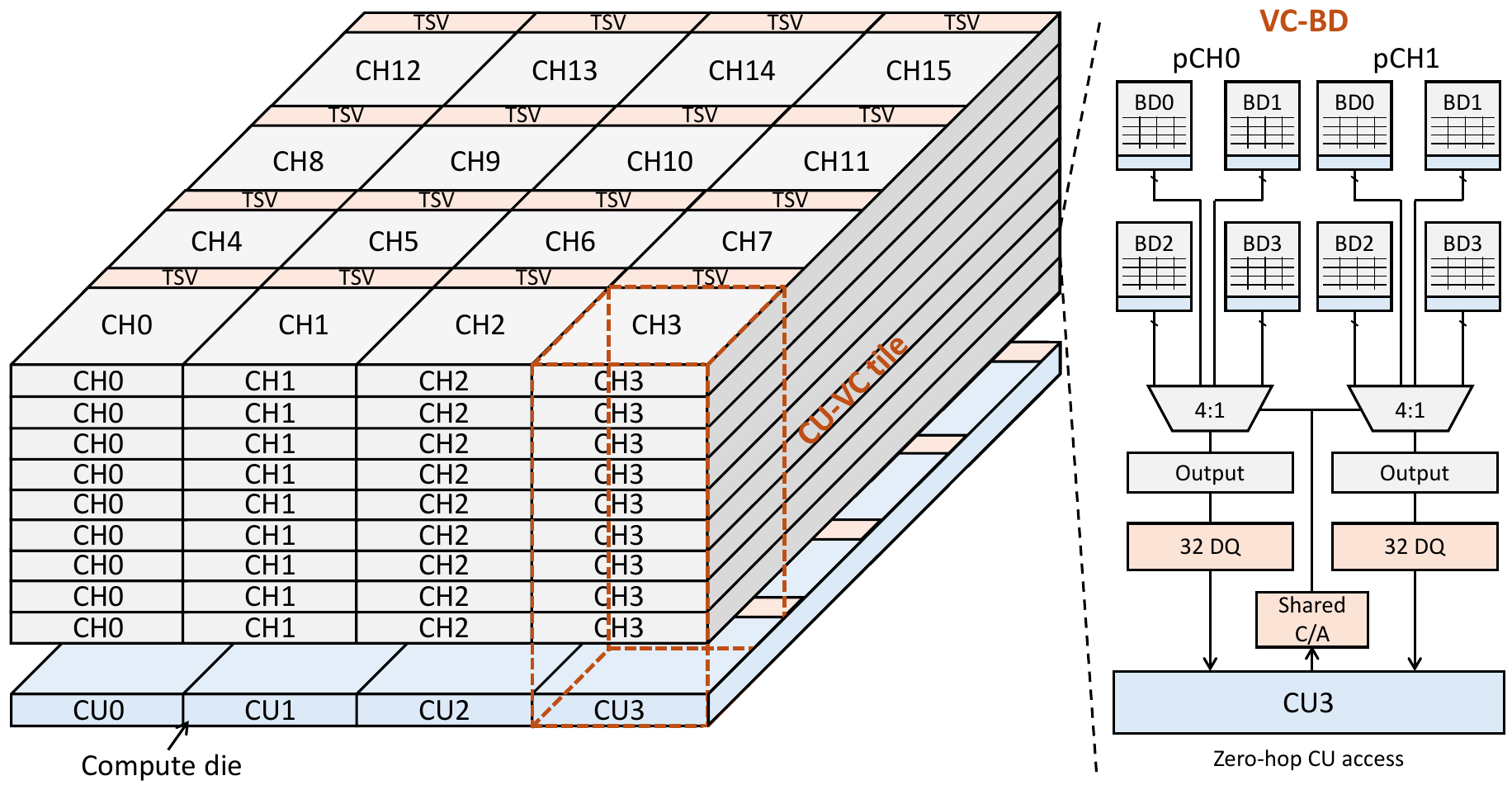}
\caption{Verti-Channel HBM architecture for memory-on-processor stack.}
\label{fig:vc-hbm}
\vspace{-0.1in}
\end{figure}

Fig.~\ref{fig:vc-hbm} shows the VC-HBM architecture, with 16 channels as example. Each HBM channel is realized as a vertical VC that traverses all DRAM dies in the stack.
On each DRAM die, the banks and bank groups assigned to a channel form a compact region with the channel's TSV array distributed in the gaps between bank groups. We model the compute die as $N$=32 CUs, each containing a group of PEs. Conventional HBM base-die functions are integrated into the compute die~\cite{iedm2025}. All $N$ channel regions tile each die, and their locations match the $N$ CU regions on the compute die. This rearrangement preserves the bank count and capacity of each channel.
The compact VC footprint makes it practical to organize each pseudo channel's banks into four bank domains per die (VC-BD), each with its own column read path and column-interface circuitry. These four paths replace the two shared paths of a conventional bank-group organization. The data path runs from bank output through the domain column path and a 4:1 mux at the local output interface to shared output circuitry and DQ TSVs. The four internal paths share one external 32-bit pseudo-channel interface, so no additional DQ TSVs are required. Existing address bits select the domain without adding commands or interface signals, and the bank core is unchanged.
The model retains one controller per channel. The endpoint of controller $i$ is placed at the TSV array of VC $i$ within the region of CU $i$. Each controller serves one VC and accepts requests from any CU, while address mapping assigns VC $i$ as the primary channel of CU $i$. Therefore, a primary-channel access enters the local endpoint directly, and a remote channel access traverses the inter-CU fabric before reaching its destination endpoint. Controller count, queues, and scheduling match planar. Endpoint routing must fit CU footprints.
Increasing stack height adds stack ID (SID) ranks, banks, and bank groups along each VC. The $N$ channel IDs and CU-to-VC mapping remain unchanged.
The architecture preserves HBM4 access granularity, bank addressing, per-channel capacity, and C/A and DQ signal count~\cite{jedec_hbm4}. Each VC provisions 120 channel-local signal connections, matching HBM4's per-channel C/A, DQ, clock, strobe, and sideband interface~\cite{jedec_hbm4}.
The compute die channel controller also selects each VC's refresh rate. It estimates the hottest-bank temperature from CU power and memory activity combined with coarse SID temperature readings, and applies a 3$^\circ$C safety margin. At 85 and 95$^\circ$C trip points~\cite{dataconvection} the controller increases REFpb command frequency to 2$\times$ and 4$\times$ the base rate. The bank refresh sequence and command duration are unchanged, and no new sensing or decision logic is placed on the DRAM dies.

\subsection{Mapping and Placement Strategies}

The physical address retains the conventional channel identifier, which also identifies the destination VC. An access is local when this identifier matches the requester CU ID. A local access bypasses the inter-CU fabric, while a remote access pays distance-dependent hop latency and energy. Software places a CU's reusable data in its primary VC. Remote access remains available for shared or nonlocal data.
VC-HBM also permits compute and its data to be placed together for thermal management. With a conventional planar layout, assigning compute to a cooler location leaves the channel endpoint fixed and retains a horizontal fabric path. VC-HBM assigns the compute task and its data to the same destination tile before execution, which spreads heat while maintaining a local return path. The evaluated mapping uses profiled accesses to identify the two hottest tasks and tests all 32$\times$31 assignments to distinct tiles. It selects the assignment with the lowest predicted peak temperature. 
We use an offline joint mapping method, where every candidate keeps the task data local, so the search changes their physical heat locations without adding fabric hops.

\subsection{VC-Local KV Cache Execution}

VC-HBM exhibits favorable execution properties for long-context large model decoding, which repeatedly scans KV cache pages. We assign each KV head a fixed set of VC owners across layers and range-shard each layer's pages within that set. 
Fixed cross-layer ownership keeps query destinations stable across layers. The allocator then selects multiple owners when a head's aggregate allocation exceeds the free capacity of one VC, or when parallel local channels improve scan bandwidth. It selects one owner when capacity and bandwidth permit.
For each attention layer, the requester sends the query to the relevant owner CUs. Each owner reads its assigned KV pages from its aligned VC and computes an online-softmax partial state containing the maximum, normalization sum, and weighted-value sum. A CU-side reduction tree combines these states into the exact attention result. Conventional requester execution returns remote KV vectors to one CU. VC-local execution keeps these vectors within their owner CU-VC tiles and exchanges only the query and compact partial states over the CU fabric. Thus, it preserves VC-HBM's short bank-to-TSV and TSV-to-CU paths, reduces fabric traffic and energy, and scans multiple VCs concurrently on the accelerator's existing CUs without the added memory-side logic of processing-in-memory designs~\cite{jeon2026dyca}.

\section{Evaluation and Results}
\label{sec:physical}

\begin{table}[t]
\centering
\caption{Modeling parameters.}
\label{tab:params}
\setlength{\tabcolsep}{3pt}
\begin{tabular}{lc}
\toprule
Parameter & Value \\
\midrule
Number of channels & 32 \\ 
TSV capacitance, resistance~\cite{foldedbanks} & 11.6 fF, 154.9 m$\Omega$ \\ 
\midrule
Logic, DRAM die thickness & 100, 50 $\mu$m \\ 
Hybrid-bond interface & 2 $\mu$m, 4.8 W/(m$\cdot$K) \\ 
Silicon conductivity & 130 W/(m$\cdot$K) \\ 
Copper sink, spreader conductivity & 400 W/(m$\cdot$K) \\ 
Heat sink, spreader width & 60, 30 mm \\ 
Ambient, convection & 20$^\circ$C, 0.1 K/W \\ 
\bottomrule
\end{tabular}
\vspace{-0.1in}
\end{table}

\subsection{Physical Modeling and Evaluation} 
The physical analysis evaluates VC-HBM's structural properties through thermal simulation and energy modeling.
The reference baseline is planar dedicated slice partitioning with 32-way channel-private ownership. Each CU is assigned a private channel slice, but the channel's TSV column remains centralized with lateral BEOL routing. This baseline matches VC-HBM's logical mapping and differs only in physical TSV placement, which separates the contribution of vertical alignment from the contribution of channel privatization.
Table \ref{tab:params} lists the stack geometry, material constants, and cooling parameters, with thermal constants from prior work~\cite{iedm2025,itherm2020}.
The thermal model uses HotSpot 6.0 with detailed 3D conduction~\cite{hotspot}. 
The energy model applies an analytically composed data movement cost to each CU-to-VC request~\cite{foldedbanks}, with the movement energy of the planar baseline modeled to be 2.55 pJ/bit. 
The modeled floorplan reduces the bank-to-TSV distance from 1850 to 200~$\mu$m.
This reduces the corresponding energy term to 0.22 pJ/bit and total data movement energy to 0.76 pJ/bit, 70.2\% lower than the baseline.
The refresh evaluation uses a separate command-level model with a 0.5 ms update interval and a 3$^\circ$C margin. Local and global policies use the same CU control and differ only in refresh rate granularity.
We calibrate the 120 W logic and 40 W planar-movement operating point to obtain a 140.8$^\circ$C peak DRAM temperature, aligned with a reported 3D HBM-on-GPU result~\cite{iedm2025}.
When scaled from an iso-HBM4 TSV block area that includes keep-out zones and routing, VC-HBM's 120 channel-local signals occupy 0.059 mm$^2$ on each die, or 3.64\% of the modeled 0.9 mm $\times$ 1.8 mm VC region~\cite{foldedbanks}. 
A doubled-DQ sensitivity of 192 signals occupies 0.094 mm$^2$, or 5.81\%.
VC-BD adds 0.72\% area overhead and 18 mW power overhead per DRAM die, while only adding 30 ps latency. 

\subsection{Workload Setup}
The FLAME-MoE routing trace is a sparse mixture-of-experts (MoE) inference workload~\cite{flamemoe}. Its activity concentrates heat on a few tiles, and we model the two hottest as the dominant hotspot. The Llama-3.1-8B workload uses the model's 128K token context, with weights sharded by 32-way tensor parallelism and each KV head's cache pages distributed across four VCs~\cite{grattafiori2024llama}.
We evaluate VC-local KV execution separately using BF16 capacity and traffic at the same 128K token context. Each KV head uses a fixed owner set across the 32 layers, with pages for every layer range-sharded among two or four owners. We use Ramulator 2 to model the KV reads, and BookSim 2 to model requester traffic, query multicast, and partial-state reduction on the CU fabric~\cite{luo2023ramulator, booksim2}. We compare requester execution, VC-local execution, and the same owner execution on the distributed-TSV planar baseline across CU fabric loads from 0.25 to 0.85. The reported KV-cache service time combines HBM KV service and CU fabric service.
The same workloads are evaluated under five configurations. The centralized planar baseline serves as the reference, and a distributed-TSV planar shortens the bank-to-TSV route with 16 shared TSV arrays and no CU alignment. A distributed-joint configuration applies the same hot tile assignment to the distributed-TSV planar. VC tile-local placement uses the CU-VC binding with local memory placement. VC joint mapping combines tile-local memory placement with hot tile assignment to thermally separated positions. Expert and dense model weight shards and KV cache shards are reused, so placement or replication is amortized without continuous migration.

\begin{figure}[t]
\centering
\includegraphics[width=\columnwidth]{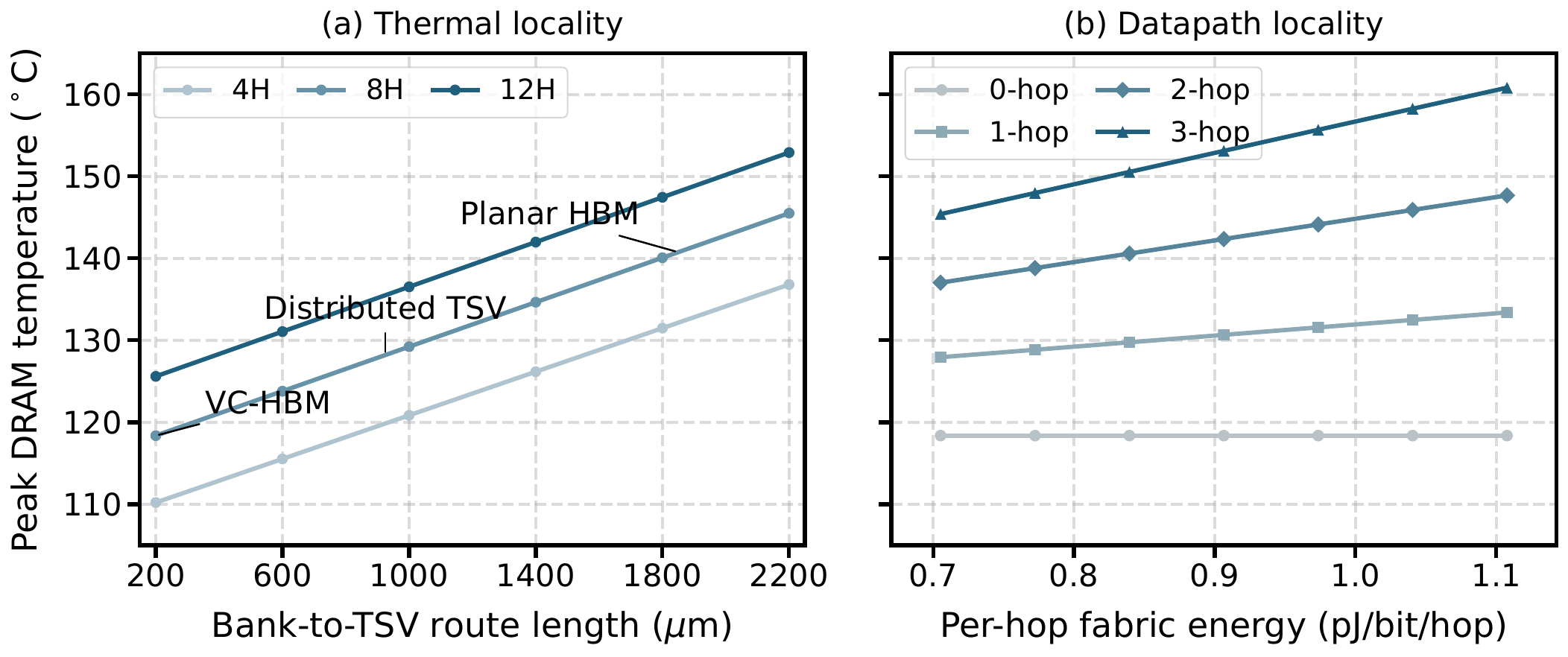}
\vspace{-0.2in}
\caption{Ablation studies on (a) thermal and (b) datapath locality effects.}
\label{fig:thermal_ablation}
\end{figure}

\subsection{Hardware Evaluation and Locality Effects}

The locality ablations use 120 W logic power, 40 W planar movement power, and a 15.7 Tb/s data rate.
The system evaluation uses 120 W logic power at 8.8 Tb/s, which defines normalized load 1.0 and is lower than the ablation rate, because the system model also considers inter-CU fabric heat. At that point, centralized planar draws 22.4 W movement plus 9.9 W inter-CU fabric power, and VC draws 6.7 W movement with no inter-CU fabric power.

Shortening the bank-to-TSV route from the planar 1850 $\mu$m column to VC's 200 $\mu$m local placement lowers movement power from 40.0 to 11.9 W and reduces peak DRAM temperature by 22.4$^\circ$C at 8H, from 140.8 to 118.4$^\circ$C (Fig.~\ref{fig:thermal_ablation}a). A distributed-TSV planar at 925 $\mu$m captures 12.6$^\circ$C of this reduction, and VC's thin per-CU slice adds a further 9.8$^\circ$C. The reduction holds near 22$^\circ$C from 4H to 12H as absolute temperature climbs. 

An aligned VC returns local data directly above its CU in zero compute die hops, so it avoids the energy, latency, and heat that an offset or centralized landing pays to cross the mesh. Over a zero-hop to three-hop range, fabric energy rises from 0.25 to 2.85 pJ/bit and mean return latency rises from 8.8 to 21.8 cycles, so zero-hop VC alignment cuts them by 78.2–91.3\% and 35.3–59.8\% relative to one-hop to three-hop fabric traversal. This compute die fabric power conducts into the DRAM stack, so alignment also removes an induced peak-temperature rise of 11.8$^\circ$C at one hop and 33.3$^\circ$C at three hops, which stays substantial across the fabric energy range (Fig.~\ref{fig:thermal_ablation}b).

\begin{figure}[t]
\centering
\includegraphics[width=\columnwidth]{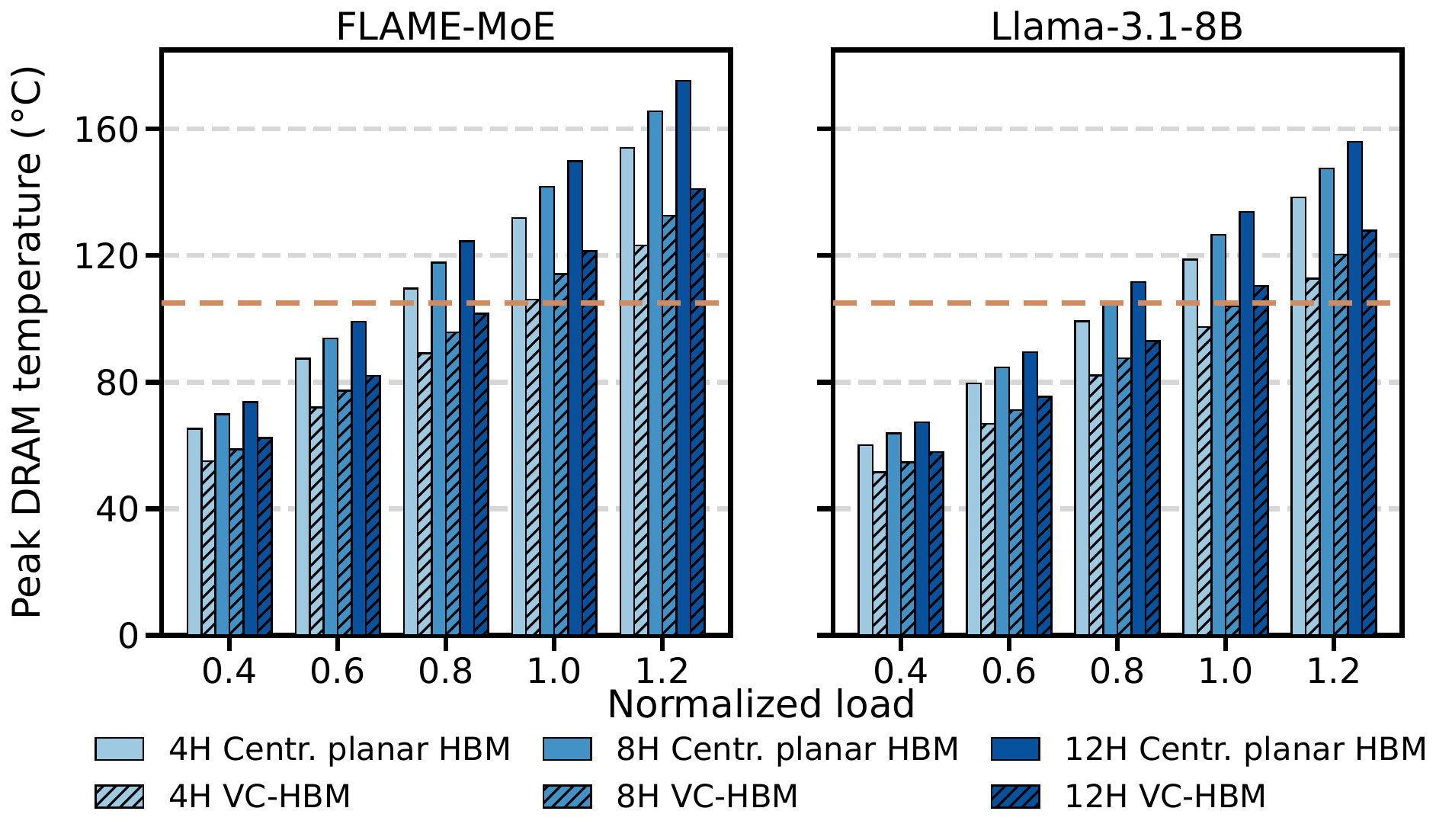}
\vspace{-0.15in}
\caption{Peak DRAM temperature versus normalized load for centralized planar HBM and VC-HBM at 4H, 8H, and 12H on FLAME-MoE and Llama-3.1. The dashed line marks the 105$^\circ$C retention limit.}
\label{fig:thermal_workload}
\end{figure}

\begin{figure}[t]
\centering
\includegraphics[width=\columnwidth]{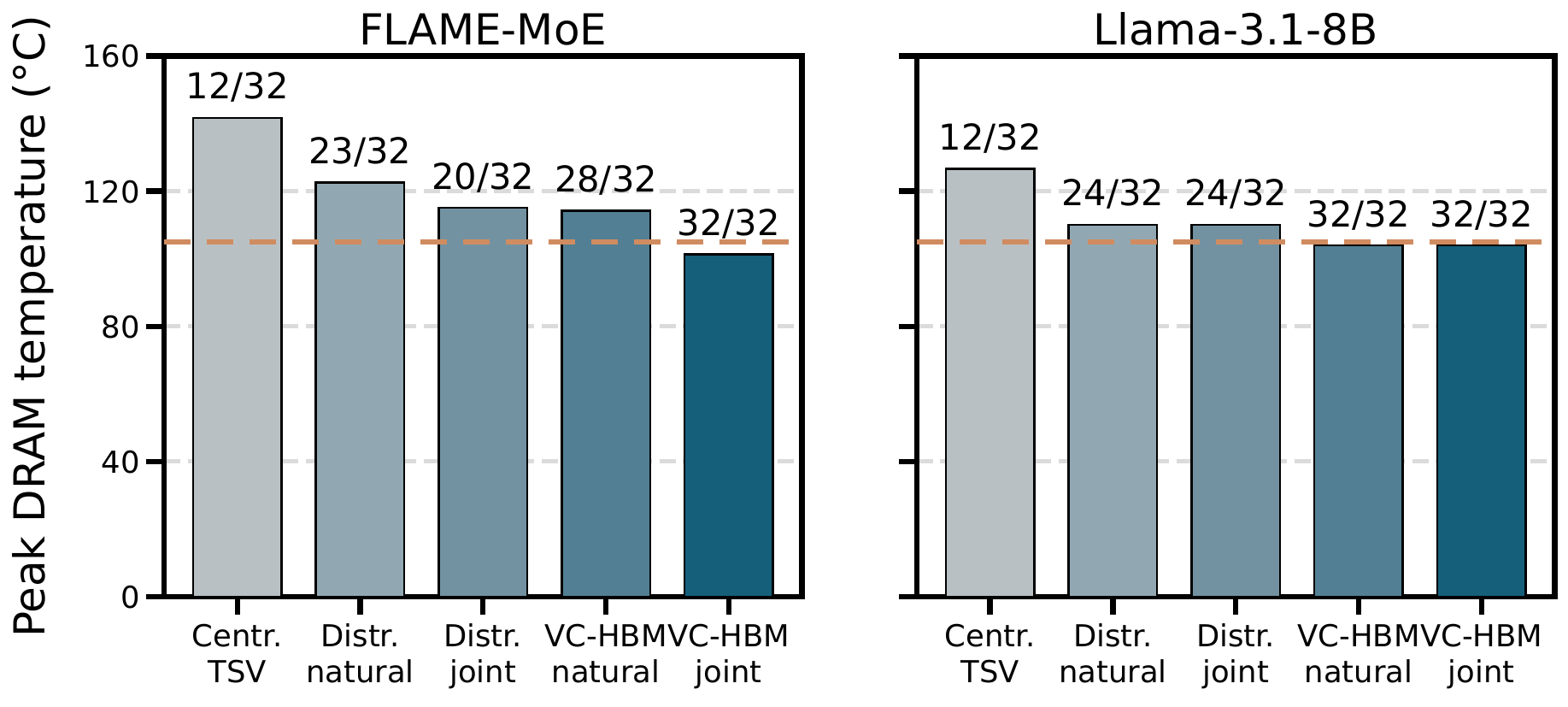}
\vspace{-0.15in}
\caption{Peak DRAM temperature and VC count below 105$^\circ$C on FLAME-MoE and Llama-3.1. Distributed joint applies joint placement to distributed-TSV planar. The dashed line marks the 105$^\circ$C retention limit.}
\label{fig:joint_mapping}
\end{figure}

\begin{table}[t]
\centering
\caption{VC-HBM against related HBM architectures.}
\label{tab:comparison}
\setlength{\tabcolsep}{3pt}
\begin{tabular}{lccccc}
\toprule
Design & TSV & CU-aligned & Core & pJ/bit & Target \\
\midrule
Centralized-TSV planar & central & no & intact & 2.55 & general  \\
Distributed-TSV planar & distr. & no & intact & 1.55 & thermal \\
Folded Banks~\cite{foldedbanks} & distr. & no & mod. & 0.58 & random BW \\
SPIRE-HBM~\cite{spire} & central & no & intact & 2.55 & column BW \\
VC-HBM & distr. & yes & intact & 0.76 & locality \\
\bottomrule
\end{tabular}
\vspace{-0.1in}
\end{table}

\subsection{System-Level Evaluation}

\noindent\textbf{Workload performance.}
Under the natural mapping at 8H and 1.0 normalized load, placing each CU's local data in its VC lowers peak DRAM temperature to 114.2$^\circ$C on FLAME-MoE and 104.0$^\circ$C on Llama-3.1, against 141.7 and 126.6$^\circ$C for a centralized planar and 122.5 and 110.1$^\circ$C for a distributed-TSV planar. The 27.5$^\circ$C FLAME-MoE reduction is insensitive to locality, falling only to 26.2$^\circ$C when a fifth of accesses are one-hop remote. Joint mapping then separates the hot experts and lowers FLAME-MoE to 101.3$^\circ$C, while Llama-3.1 remains at 104.0$^\circ$C. The temperature reduction increases the normalized load supported before reaching a thermal limit. At a 105$^\circ$C cap, VC supports 1.28$\times$ the load of centralized planar and 1.07$\times$ that of distributed planar.
Joint placement is available to both organizations. On FLAME-MoE, a distributed-TSV planar lowers its peak by 7.4$^\circ$C, but relocating compute away from its fixed channel endpoint raises fabric power from 3.1 to 8.0 W. 
Aligning 32 planar channel endpoints to CUs also permits zero-hop access. With planar bank ownership preserved, VC-HBM remains 3.9$^\circ$C cooler on FLAME-MoE and 4.2$^\circ$C cooler on Llama-3.1 under natural mapping.
The vertical CU-VC binding uniquely provides both short bank-to-TSV routes and locality-preserving joint placement.
Under uniform demand, Llama-3.1 has no hotspot to spread and neither organization gains from placement.
VC-local KV execution adds a dataflow benefit for long-context decoding. At 128K and batch one, a KV head spans 2.0 GiB across all 32 Llama-3.1 layers, exceeding the 1.53 GiB free in one VC, so we assign four owners to distribute KV scans across local VCs.
At a 0.7 CU fabric load, VC-local KV cache execution reduces KV movement energy by 56.9\% over requester execution. It reaches 5.4$\times$ the service rate of the same four-owner distributed-TSV planar configuration because each owner reads locally. 
KV scan is 52\% of the per-token decode stream at 128K and batch one, so the full stream is serviced 1.7$\times$ faster.
VC-BD further reduces access energy by 40.95\% to 49.77\% compared with a distributed-planar four-domain organization at matched bandwidth. Stream energy falls from 1.58 to 0.79 pJ/bit. Against conventional HBM4, VC-BD delivers 21.8\% higher bandwidth and 69.3\% lower access energy.

\noindent\textbf{Per-VC adaptive refresh.}
Per-VC adaptive refresh reduces refresh operations by up to 49.4\% and memory energy by 9.8\% compared with global adaptive refresh. On identical temperature fields, the compact VC footprint avoids 23.5\% of the refresh operations that planar requires, because fewer banks within a channel share a hot region. On FLAME-MoE, VC keeps 28 of 32 VCs below 105$^\circ$C, against 12 of 32 for a centralized planar and 23 of 32 for a distributed-TSV planar. On Llama-3.1, VC's 104$^\circ$C peak already keeps all 32 valid, against 12 and 24 of 32 for the two planar baselines.
Table~\ref{tab:comparison} compares HBM architectures by physical locality and DRAM-side movement energy.

\section{Conclusion}
\label{sec:conclusion}

Verti-Channel HBM turns an HBM channel from a logical partition into a physical CU-VC stack that co-locates a CU with its memory through local TSV placement and vertical binding. Because a compute task and its local data share one vertical region, thermal-aware placement can assign them to a cooler tile while retaining a local bank-to-TSV and TSV-to-CU path. This lowers peak temperature, supports higher normalized load before a thermal cap. The same compact channel footprint that reduces movement heat enables dedicated bank-domain column paths and per-VC adaptive refresh. Per-VC adaptive refresh cuts refresh operations by up to 49.4\%. VC-local KV cache execution further keeps distributed KV scans in owner CU-VC tiles and exchanges only queries and compact partial states over the CU fabric during long-context decoding.


\clearpage

\bibliographystyle{IEEEtran}
\bibliography{citations2}

@inproceedings{adaikkalavan20262,
  title={AMD Instinct MI350 Series GPUs: CDNA 4-Based 3D-Stacked 3nm XCDs and 6nm IODs for AI Applications},
  author={Adaikkalavan, Ramasamy and Smith, Alan and Singh, Teja and Rangarajan, Sundar and Chapman, Eric and Naffziger, Samuel and Maiyuran, Subramaniam and Chen, Candy and Sundaram, Sriram and Silla, Mark and others},
  booktitle={IEEE International Solid-State Circuits Conference (ISSCC)},
  year={2026}
}

@inproceedings{iedm2025,
  author    = {Yukai Chen and Melina Lofrano and Diksha Moolchandani and Herman Oprins and Geert Van der Plas and Julien Ryckaert and Dwaipayan Biswas and James Myers},
  title     = {Breaking Thermal Bottleneck in 3D HBM-on-GPU Integration via System-Technology Co-Optimization},
  booktitle = {IEEE International Electron Devices Meeting (IEDM)},
  year      = {2025}
}

@misc{jedec_hbm4,
  author = {{JEDEC}},
  title  = {{JESD270-4}: High Bandwidth Memory ({HBM4}) {DRAM}},
  year   = {2025}
}

@inproceedings{foldedbanks,
  author    = {Vignesh Adhinarayanan and Bradford M. Beckmann and Wantong Li and Mohammad Seyedzadeh and Sergey Blagodurov and Derrick Aguren and Hayden Hyungdong Lee},
  title     = {Folded Banks: 3D-Stacked HBM Design for Fine-Grained Random-Access Bandwidth},
  booktitle = {ACM/IEEE International Symposium on Computer Architecture (ISCA)},
  year      = {2025}
}

@article{dataconvection,
  author  = {Soheil Khadirsharbiyani and Jagadish Kotra and Karthik Rao and Mahmut T. Kandemir},
  title   = {Data Convection: A GPU-Driven Case Study for Thermal-Aware Data Placement in 3D DRAMs},
  journal = {Proceedings of the ACM on Measurement and Analysis of Computing Systems (POMACS)},
  volume  = {6},
  number  = {1},
  year    = {2022}
}

@inproceedings{fgdram,
  author    = {Mike O'Connor and Niladrish Chatterjee and Donghyuk Lee and John M. Wilson and Aditya Agrawal and Stephen W. Keckler and William J. Dally},
  title     = {Fine-Grained DRAM: Energy-Efficient DRAM for Extreme Bandwidth Systems},
  booktitle = {IEEE/ACM International Symposium on Microarchitecture (MICRO)},
  year      = {2017}
}

@inproceedings{nam2026rome,
  title={RoMe: Row Granularity Access Memory System for Large Language Models},
  author={Nam, Hwayong and Baek, Seungmin and Kim, Jumin and Kim, Michael Jaemin and Ahn, Jung Ho},
  booktitle={IEEE International Symposium on High-Performance Computer Architecture (HPCA)},
  year={2026}
}

@article{sikal2024ml,
  title={Ml-based thermal and cache contention alleviation on clustered manycores with 3-d hbm},
  author={Sikal, Mohammed Bakr and Khdr, Heba and Siddhu, Lokesh and Henkel, J{\"o}rg},
  journal={IEEE Transactions on Computer-Aided Design of Integrated Circuits and Systems (TCAD)},
  volume={43},
  number={11},
  pages={3614--3625},
  year={2024}
}

@inproceedings{itherm2020,
  author    = {Herman Oprins and Vladimir Cherman and Tomas Webers and Soon-Wook Kim and Joeri De Vos and Geert Van der Plas and Eric Beyne},
  title     = {3D Wafer-to-Wafer Bonding Thermal Resistance Comparison: Hybrid Cu/dielectric Bonding versus Dielectric via-last Bonding},
  booktitle = {IEEE Intersociety Conference on Thermal and Thermomechanical Phenomena in Electronic Systems (ITherm)},
  year      = {2020}
}

@article{hotspot,
  title={Hotspot 6.0: Validation, acceleration and extension},
  author={Zhang, Runjie and Stan, Mircea R and Skadron, Kevin},
  journal={University of Virginia, Tech. Rep},
  volume={15},
  number={4},
  pages={1--8},
  year={2015}
}

@article{flamemoe,
  author  = {Hao Kang and Zichun Yu and Chenyan Xiong},
  title   = {{FLAME-MoE}: A Transparent End-to-End Research Platform for Mixture-of-Experts Language Models},
  journal = {arXiv:2505.20225},
  year    = {2025}
}

@article{grattafiori2024llama,
  title={The llama 3 herd of models},
  author={Grattafiori, Aaron and Dubey, Abhimanyu and Jauhri, Abhinav and Pandey, Abhinav and Kadian, Abhishek and Al-Dahle, Ahmad and Letman, Aiesha and Mathur, Akhil and Schelten, Alan and Vaughan, Alex and others},
  journal={arXiv:2407.21783},
  year={2024}
}

@article{spire,
  title={SPIRE-HBM: A Sub-Pseudo-Channel Architecture for HBM4 Bandwidth Scaling},
  author={Lee, Jungsul and Lee, Eojin},
  journal={IEEE Computer Architecture Letters},
  year={2026}
}

@inproceedings{ahn2015scalable,
  title={A scalable processing-in-memory accelerator for parallel graph processing},
  author={Ahn, Junwhan and Hong, Sungpack and Yoo, Sungjoo and Mutlu, Onur and Choi, Kiyoung},
  booktitle={ACM/IEEE International Symposium on Computer Architecture (ISCA)},
  year={2015}
}

@inproceedings{booksim2,
  title={A detailed and flexible cycle-accurate network-on-chip simulator},
  author={Jiang, Nan and Becker, Daniel U and Michelogiannakis, George and Balfour, James and Towles, Brian and Shaw, David E and Kim, John and Dally, William J},
  booktitle={IEEE International Symposium on Performance Analysis of Systems and Software (ISPASS)},
  year={2013}
}

@article{luo2023ramulator,
  title={Ramulator 2.0: A modern, modular, and extensible dram simulator},
  author={Luo, Haocong and Tu{\u{g}}rul, Yahya Can and Bostanc{\i}, F Nisa and Olgun, Ataberk and Ya{\u{g}}l{\i}k{\c{c}}{\i}, A Giray and Mutlu, Onur},
  journal={IEEE Computer Architecture Letters},
  volume={23},
  number={1},
  pages={112--116},
  year={2023}
}

@article{jeon2026dyca,
  title={DYCA-HBM: Accelerating Long-Context LLM on HBM-PIM with Dynamic Channel-Allocation},
  author={Jeon, Sangkyu and Lee, Jungsul and Lee, Eojin and Ryu, Sungju},
  journal={IEEE Computer Architecture Letters},
  year={2026},
  publisher={IEEE}
}

@inproceedings{yogananda2026hbm,
  author    = {Tharunya Yogananda and Wantong Li},
  title     = {Beyond Host-Side Control: HBM Controller Partitioning Across Host and HBM Base Dies},
  booktitle = {IEEE International 3D Systems Integration Conference (3DIC)},
  year      = {2026}
}

@article{sharda2025stacked,
  author  = {Janak Sharda and Madison Manley and Jungyoun Kwak and Chinsung Park and Muhannad Bakir and Shimeng Yu},
  title   = {3-D Stacked HBM and Compute Accelerators for LLM: Optimizing Thermal Management and Power Delivery Efficiency},
  journal = {IEEE Journal on Exploratory Solid-State Computational Devices and Circuits},
  volume  = {11},
  pages   = {116--122},
  year    = {2025},
  doi     = {10.1109/JXCDC.2025.3617298}
}

@article{cao2026pnm,
  author  = {Y. Cao and J. Jiang and H. Jiang and Q. Zhang and X. Jiang and F. Zuo and S. Wang and F. Bai and Y. Guo and C. Dou and J. Yang and H. Lv and Q. Liu and M. Liu},
  title   = {A Comprehensive Analysis and Chip Implementation of Hybrid-Bonding-Based 3D-DRAM Process-Near-Memory Design for LLM Inference},
  journal = {IEEE Journal of Solid-State Circuits},
  year    = {2026},
  doi     = {10.1109/JSSC.2026.3733213}
}

@article{yoon2026nmchbm,
  author  = {Jiwon Yoon and Seongguk Kim and Keeyoung Son and Seonguk Choi and Junghyun Lee and Haeyeon Kim and Taein Shin and Joonsang Park and Haeseok Suh and Hyunjun An and Youngwoo Kim and Joungho Kim},
  title   = {3D NMC-HBM: Design of 3D Near Memory Computing Architecture in High Bandwidth Memory Considering Signal/Power Integrity and Computing Performance},
  journal = {IEEE Transactions on Computer-Aided Design of Integrated Circuits and Systems},
  year    = {2026},
  doi     = {10.1109/TCAD.2026.3669484}
}

@inproceedings{chen2026glass,
  author    = {Pin-Jun Chen and Janak Sharda and Po-Kai Hsu and Min Gyu Park and Sung Kyu Lim and Muhannad Bakir and Shimeng Yu},
  title     = {3D Stacked GPU Architecture with Ultra-Thin 3D DRAM Dies and Voltage Regulators Embedded into Glass Substrate},
  booktitle = {IEEE Electronic Components and Technology Conference (ECTC)},
  year      = {2026},
  doi       = {10.1109/ECTC51846.2026.00241}
}

@inproceedings{yang2026vdie,
  author    = {Heesoo Yang and H. Kim and Y. Choi and S. Lee and D. Kam and H. Jung and Y. Lee and S. Kim and J. Kwon},
  title     = {Vertical-Die (V-die) 3.5D Integration for Cool Ultrahigh-Bandwidth Memory Systems},
  booktitle = {IEEE/JSAP Symposium on VLSI Technology and Circuits (VLSI)},
  year      = {2026},
  doi       = {10.1109/VLSITechnologyandCir65830.2026.11577552}
}

@article{li2023h3datten,
  title={H3datten: Heterogeneous 3-d integrated hybrid analog and digital compute-in-memory accelerator for vision transformer self-attention},
  author={Li, Wantong and Manley, Madison and Read, James and Kaul, Ankit and Bakir, Muhannad S and Yu, Shimeng},
  journal={IEEE Transactions on Very Large Scale Integration (VLSI) Systems},
  volume={31},
  number={10},
  pages={1592--1602},
  year={2023},
  publisher={IEEE}
}

\end{document}